\documentclass[utf8]{frontiersinFPHY_FAMS}

\newif\ifarxiv
\arxivtrue             % arXiv version
\setcitestyle{square}

\usepackage{url,hyperref,microtype,lineno}
\usepackage{graphicx,amsmath,amssymb,booktabs}
\usepackage{setspace}
\usepackage{comment}
\usepackage{etoolbox}

\ifarxiv

    \makeatletter

    \patchcmd{\@maketitle}
        {\includegraphics[width=12pc,angle=0]{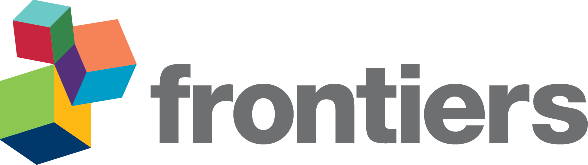}}
        {\textnormal{\textsc{Preprint}}}
        {}
        {\PackageWarning{preprint}{Logo patch failed}}

    \patchcmd{\ps@headings}
        {Frontiers}
        {Preprint}
        {}
        {\PackageWarning{preprint}{Odd footer patch failed}}

    \patchcmd{\ps@headings}
        {Frontiers}
        {Preprint}
        {}
        {\PackageWarning{preprint}{Even footer patch failed}}

    \makeatother

\fi
\newcommand{\manuscriptfig}[2]{%
    \IfFileExists{#1}{%
        \includegraphics[width=#2\linewidth]{#1}%
    }{%
        \fbox{%
            \parbox[c][3cm][c]{0.9\linewidth}{%
                \centering
                Figure file required:
                \texttt{\detokenize{#1}}
            }%
        }%
    }%
}

\def\keyFont{\fontsize{8}{11}\helveticabold}
\def\firstAuthorLast{Zapata Bascu\~n\'an et~al.}

\def\Authors{%
F. Zapata Bascu\~n\'an\,$^{1,*}$,
A. Fuster\,$^{1}$,
M. Hampel\,$^{1}$,
A. Sedoski Acroce\,$^{1}$,
A. Riello\,$^{1}$,
P. Strazzeri\,$^{1}$,
C. Varela\,$^{1}$,
D. Gorbe\~na\,$^{1}$,
G. Di Innocenti\,$^{1}$,
A. Elsenhans\,$^{2}$,
F. Alcalde Bessia\,$^{3}$,
and M. Platino\,$^{1}$%
}

\def\Address{%
$^{1}$Instituto de Tecnologías en Detección y Astropartículas (CNEA, CONICET, UNSAM), Comisión Nacional de Energía Atómica, Centro Atómico
Constituyentes, Av. Gral Paz 1499, (1650) Villa Maipú, Argentina

$^{2}$ Institute for Data Processing and Electronics (IPE), Karlsruhe Institute of Technology, Germany

$^{3}$ Instituto Balseiro, Comisión Nacional de Energía Atómica, Argentina
}
\def\corrAuthor{Fernanda Zapata Bascu\~n\'an}
\def\corrEmail{fernanda.zapata@iteda.gob.ar}

\begin{document}

\onecolumn
% Compact float layout
\setcounter{topnumber}{5}
\setcounter{bottomnumber}{5}
\setcounter{totalnumber}{8}

\renewcommand{\topfraction}{0.95}
\renewcommand{\bottomfraction}{0.90}
\renewcommand{\textfraction}{0.05}
\renewcommand{\floatpagefraction}{0.75}

\setlength{\floatsep}{8pt plus 2pt minus 2pt}
\setlength{\textfloatsep}{10pt plus 2pt minus 2pt}
\setlength{\intextsep}{8pt plus 2pt minus 2pt}
\firstpage{1}

\title[Optical Coupling Region Localization]
{Spatial Localization of the Optical Coupling Region
of a Wavelength-Shifting Fiber in a Single-Photon Avalanche Diode Readout}
\author[\firstAuthorLast]{\Authors}
\address{}
\correspondance{}{}
\extraAuth{}

\maketitle

% Confirm word count in the final editorial compilation. Figures: 4; tables: 3.

\begin{abstract}
\section{}
Scintillator-based muon telescopes for underground laboratories require optical readout of the light generated by particles crossing the detector. This study investigates the localization of the optical coupling region to restrict subsequent acquisitions to a subset of the photosensitive array. Pixel-wise event-rate measurements were performed on a CMOS single-photon avalanche diode (SPAD) readout containing 1,980 pixels, with and without a coupled wavelength-shifting fiber. The no-fiber measurement yielded a mean dark count rate of 2.700~kHz per pixel and a spatial standard deviation of 0.950~kHz per pixel. Background subtraction characterized the spatial rate excess, while density-based clustering of recorded activity identified 15 microclusters and showed stable localization for partitions into five to seven superclusters. Using the nominal fiber radius of 0.600~mm, the identified region enclosed 55.84\% of the clustering support and contained both the dominant optical response peak and the estimated mechanical reference, with a nominal center-to-reference displacement of 4.4\% of the fiber radius. Covering 23.23\% of the sensor array, this region enables a potential reduction of 76.77\% in subsequent sequential pixel acquisitions, with corresponding potential benefits for communication bandwidth requirements and readout efficiency, without prior knowledge of the coupling position.

\tiny
\keyFont{
\section{Keywords:}
single-photon avalanche diode,
wavelength-shifting fiber,
dark count rate,
background subtraction,
fiber core coupling,
DBSCAN,
spatial localization
}
\end{abstract}

\section{Introduction}
\label{sec:introduction}

Measurements of the residual cosmic-ray muon flux are relevant to the characterization of baseline activity in underground astroparticle laboratories. At the Instituto de Tecnolog\'ias en Detecci\'on y Astropart\'iculas \cite{itedaAndes}, detectors for directional muon-flux measurements are being developed in the context of the proposed ANDES laboratory \cite{bertou2018andes}. This laboratory study addresses the optical readout of a plastic scintillator bar for such detectors.

A charged particle crossing the scintillator generates light. A wavelength-shifting (WLS) fiber \cite{saintgobain2017fibers} absorbs part of this light, re-emits it at longer wavelengths, and guides a fraction of the photons toward the photosensor by total internal reflection . The single-photon avalanche diode (SPAD) \cite{elsenhans2025andespix} readout records photon-induced and dark events. Spatial variations in dark activity complicate identification of the illuminated region. 

Although the optical coupling region can be approximately identified by visual inspection of the sensor response, its spatial delimitation depends on the observer's criterion. Furthermore, manufacturing and assembly tolerances may introduce differences between the nominal mechanical alignment and the effective optical response.

This work proposes a systematic, data-driven method combining statistical candidate selection, spatial clustering, and geometrical constraints derived from the nominal fiber dimensions to identify the optical coupling region without prescribing its position. The resulting region of interest (ROI) defines a subset of pixels for subsequent acquisitions, motivated by the need to reduce communication bandwidth requirements and improve readout efficiency.

\section{Materials and Methods}
\label{sec:methods}
The localization procedure combines statistical candidate selection, density-based spatial clustering (DBSCAN)\cite{ester1996dbscan}, and weighted KMeans \cite{ackerman2012weighted} to identify and associate localized response structures. The nominal fiber radius constrains the spatial extent of the localization disk, whose position is determined by maximizing the enclosed clustering support.

Localization stability is evaluated across different supercluster partitions. Neither the nominal mechanical position nor the dominant optical response peak is supplied as a localization coordinate; both are subsequently used as spatial references to assess the identified region.
\subsection{Experimental Setup}
\label{sec:setup}

Muon telescopes \cite{vasquez2020mute} use spatially separated scintillator planes to sample particle trajectories. The readout studied here consists of a shielded plastic scintillator bar with a WLS fiber \cite{saintgobain2017fibers} placed in a longitudinal groove on its upper surface. The fiber end is coupled off-center to the pixel array, housed in a light-tight enclosure.

The fiber re-emits scintillation light in the green spectral region. For standard single-clad plastic fibers, the manufacturer specifies a polystyrene core and a polymethylmethacrylate cladding with refractive indices of 1.60 and 1.49, respectively. The specific fiber model and cladding configuration have not been confirmed.
The coordinate system is referenced to the center of the first pixel $(c,r)=(0,0)$, with the $x$- and $y$-axes oriented along the increasing column and row indices, respectively. All spatial coordinates and distances are expressed in this reference system.
The nominal fiber center relative to the lower-left die corner was $(3.499,\,1.050)$~mm, obtained from the CAD designs of the coupling assembly and carrier PCB. Assuming nominal assembly geometry, a centered active matrix and the adopted pixel orientation, the corresponding column--row coordinates were estimated as $(93.98,\,8.50)$.

\subsection{SPAD Readout and Pixel Coordinates}
\label{sec:sensor}

The CMOS photosensor records pixel-addressed avalanche events generated by photon absorption or carriers in the absence of light. The array comprises 18 rows and 110 columns, with column and row pitches $p_{\mathrm{col}}=32.90~\mu$m and $p_{\mathrm{row}}=73.04~\mu$m. For zero-indexed column and row indices $c_i$ and $r_i$, the physical position of pixel $i$ is
\begin{equation}
 \mathbf{x}_i=(c_i p_{\mathrm{col}},r_i p_{\mathrm{row}}).
 \label{eq:pixel_coordinates}
\end{equation}
Distances are evaluated in physical units to account for the unequal pitches.

\subsection{Experimental Dataset Construction}
\label{sec:dataset_construction}

Two datasets were acquired at room temperature without active temperature control: one without the fiber, to characterize the Dark Count Rate (DCR), and one with the fiber coupled, to measure the recorded event rate in the presence of guided light.

\subsubsection{Sequential Pixel Acquisition}
\label{sec:acquisition}

Each pixel was enabled individually through its row and column addresses, measured for approximately 5~s, and its data stored with the corresponding address. The acquisition state was reset before selecting the next pixel until the entire array was scanned. This procedure measures each pixel independently. No external particle trigger was used because the experiment concerns accumulated spatial activity rather than individual muon trajectories.

\subsubsection{Hot-Pixel Masking}

The hardware enable controls operate at the row and column level and cannot mask arbitrary individual pixels without affecting others. To address these isolated, over-sensitive sensor defects without discarding whole rows or columns, previously identified hot pixels were therefore masked in software using the same mask $H$ for both datasets. The analysis domain for the rate-map comparison is
\begin{equation}
 V=(V_0\cap V_{\mathrm{f}})\setminus H,
 \label{eq:valid_pixels}
\end{equation}
where $V_0$ and $V_{\mathrm{f}}$ contain pixels with valid acquisitions without and with the fiber, respectively. Masked pixels are excluded, not assigned zero rates. Their identification is outside the scope of this study.

\subsubsection{Spatial Event-Rate Maps}

After 64-bit frame validation and address decoding, only frames associated with the selected pixel were retained. For each acquisition,
\begin{equation}
 R_i=\frac{N_i}{T_i},
 \label{eq:event_rate}
\end{equation}
where $N_i$ is the number of accepted target-pixel frames and $T_i$ is the acquisition time span. The rate permits comparisons between acquisition intervals. The rates are arranged by physical address to form the background map $B_i=R_i^{(0)}$ and the fiber-coupled map $F_i=R_i^{(\mathrm{f})}$. The latter includes dark and potentially photon-induced activity. Pile-up and dead time may cause recorded rates to depart from the incident event rate.

\subsection{Background Subtraction and Candidate Selection}
\label{sec:background}
Since the fiber response is expected to produce localized activity above the typical sensor response, a threshold of $z_{\mathrm{th}}=1.50$ was adopted to select elevated responses without prescribing the coupling position. Subsequent spatial clustering distinguishes connected structures from isolated candidates.

The local rate excess for $i\in V$ is

\begin{equation}
    \Delta R_i=F_i-B_i,
    \label{eq:excess}
\end{equation}

which accounts for spatial variations in the reference background. However, the resulting excess may include both optical contributions and changes in dark activity associated with differences in thermal, electrical, and environmental conditions between acquisitions. The residual map therefore provides a spatial reference for the additional recorded activity rather than an exclusive measurement of the optical contribution.

For clustering, $s_i$ denotes the nonnegative recorded frame-count observable in the masked response dataset. Candidate selection uses the logarithmically transformed response $u_i$ and its robust standardized score:
% The recorded DBSCAN input field is total_dedup_decodable; its upstream construction must be documented before equating it with rate excess or target-pixel counts.
\begin{align}
 u_i&=\ln(1+s_i),\label{eq:log_response}\\
 m&=\operatorname{median}(u),\qquad M=\operatorname{median}|u_i-m|,\label{eq:mad}\\
 z_i&=\frac{u_i-m}{1.4826\,M},\qquad M>0.\label{eq:robust_z}
\end{align}
The median and MAD reduce sensitivity to extreme values; the factor 1.4826 gives a Gaussian-equivalent dispersion scale. The logarithm compresses the dynamic range, without imposing an optical response shape. If the robust scale vanishes, the standard deviation of $u$ is used; if that also vanishes, all scores are set to zero. Candidates satisfy
\begin{equation}
 z_i\geq z_{\mathrm{th}}=1.50.
 \label{eq:candidate_threshold}
\end{equation}

\subsection{Microcluster Identification}
\label{sec:microclusters}

Density-based spatial clustering of applications with noise (DBSCAN) groups neighboring candidates without prescribing the number or shape of the groups. The Euclidean distance $d_{il}=\lVert\mathbf{x}_i-\mathbf{x}_l\rVert_2$ accounts for the unequal pitches. The neighborhood radius $\varepsilon=0.100$~mm exceeds the diagonal pixel separation ($\sqrt{p_{\mathrm{col}}^2+p_{\mathrm{row}}^2}\approx0.080$~mm), allowing horizontal, vertical and diagonal connectivity. A minimum sample count of two, including the point itself, retains small spatial groups while rejecting isolated candidates. These groups represent localized activity potentially associated with the fiber response.

For microcluster $k$ containing the pixel set $C_k$, its support $A_k$ and response-weighted centroid $\mathbf{m}_k$ are
\begin{equation}
 A_k=\sum_{i\in C_k}s_i,\qquad
 \mathbf{m}_k=\frac{\sum_{i\in C_k}s_i\mathbf{x}_i}{A_k},\qquad A_k>0.
 \label{eq:microcluster_centroid}
\end{equation}

Under background-dominated acquisition conditions, individual high-activity pixels do not necessarily provide reliable information about the coupling position. DBSCAN introduces a spatial connectivity criterion that identifies local structures in the accumulated sensor response without requiring temporal coincidence or knowledge of the physical origin of individual events.

The neighborhood radius of 0.100~mm establishes a local spatial scale, whereas the nominal fiber radius of 0.600~mm defines the larger geometrical scale of the coupling region. This multiscale approach allows spatially fragmented response structures to contribute to the localization without requiring a continuous illuminated region.
Microclusters with positive support provide the input for the next grouping stage.

\subsection{Supercluster Partition and Coupling Region Localization}
\label{sec:superclusters}

A spatially extended response may be fragmented into several microclusters. Their centroids are partitioned by KMeans weighted by $A_k$, with $N_{\mathrm{SC}}=3$--8 to assess localization stability. The algorithm configuration is summarized in Table~\ref{tab:sensitivity_parameters}. For the set $G_j$ of microclusters assigned to supercluster $j$, its support and weighted center are
\begin{equation}
 W_j=\sum_{k\in G_j}A_k,\qquad
 \mathbf{q}_j=\frac{\sum_{k\in G_j} A_k\mathbf{m}_k}{W_j}.
 \label{eq:supercluster_centroid}
\end{equation}
The search disk radius $R=0.600$~mm corresponds to the nominal external fiber radius, not a fitted optical width.

For a trial disk center $\mathbf{C}$, the enclosed-support fraction can be written as
\begin{align}
 I(\mathbf{C};R)&=\{j:\lVert\mathbf{q}_j-\mathbf{C}\rVert_2\leq R\},\nonumber\\
 S(\mathbf{C};R)&=\frac{\sum_{j\in I(\mathbf{C};R)}W_j}{\sum_{j=1}^{N_{\mathrm{SC}}}W_j},
 \label{eq:support}
\end{align}
For positive enclosed support, the support-weighted radial root-mean-square (RMS) compactness is
\begin{equation}
 \sigma_R=\sqrt{\frac{\sum_{j\in I(\mathbf{C};R)}W_j\lVert\mathbf{q}_j-\mathbf{C}\rVert_2^2}{\sum_{j\in I(\mathbf{C};R)}W_j}}.
 \label{eq:compactness}
\end{equation}

Candidate disk centers are the supercluster centers and the centers of radius-$R$ circles passing through each pair of supercluster centers separated by at most $2R$. Candidates are ranked by decreasing enclosed support, decreasing number of enclosed supercluster centers, and increasing RMS compactness. The latter describes spatial dispersion, not localization uncertainty.

For each partition, the selected disk center is compared with the coordinate-wise median $\mathbf{C}_{\mathrm{med}}$ across the sweep:
\begin{equation}
 \Delta d_N=\lVert\mathbf{C}_N-\mathbf{C}_{\mathrm{med}}\rVert_2.
 \label{eq:position_displacement}
\end{equation}
This displacement quantifies sensitivity to the supercluster partition.
Since the objective is to identify a spatial region rather than an isolated position, localization stability is also evaluated through the overlap between the pixel sets obtained for different supercluster partitions. The Jaccard index is defined as

\begin{equation}
    J_{ij}=
    \frac{|\Omega_i\cap\Omega_j|}
    {|\Omega_i\cup\Omega_j|},
    \label{eq:roi_overlap}
\end{equation}

where $\Omega_i$ and $\Omega_j$ denote the pixel sets selected for partitions $i$ and $j$, respectively. A value of $J_{ij}=1$ indicates identical acquisition regions.
The selected disk center $\mathbf{C}^{*}$ defines the ROI on the nominal pixel set $P$:
\begin{equation}
 \Omega_R=\{i\in P:\lVert\mathbf{x}_i-\mathbf{C}^{*}\rVert_2\leq R\}.
 \label{eq:roi}
\end{equation}
The ROI selects pixel centers rather than estimating the geometrical fiber center.
The sensitivity of the localization procedure is evaluated by comparing the disk-center coordinates, enclosed support fraction, and RMS compactness across the supercluster partitions. The candidate selection threshold, DBSCAN parameters, and physical search radius remain fixed during this analysis.

This approach examines whether increasing the number of superclusters leads to spatial stabilization of the selected optical coupling region, independently of the prescribed partition within the stable interval.
\subsection{Spatial Reference Comparison}
\label{sec:region_metrics}

The ROI is compared with the dominant peak of the smoothed positive rate-excess map and the nominal CAD-derived reference. Their containment and the potential reduction in sequential acquisitions are quantified by
\begin{equation}
 \eta=\frac{\lVert\mathbf{x}_{\mathrm{ref}}-\mathbf{C}^{*}\rVert_2}{R},\qquad
 \rho=1-\frac{|\Omega_R|}{N_{\mathrm{total}}}.
 \label{eq:region_metrics}
\end{equation}
Here $\eta\leq1$ indicates containment of a reference position and $\rho$ is the fraction of nominal array pixels excluded from subsequent scans.

\section{Results}
\label{sec:results}

\subsection{Instrumental Background and Fiber-Coupled Response}
\label{sec:background_results}

\begin{figure}[!htbp]
 \centering
  \manuscriptfig{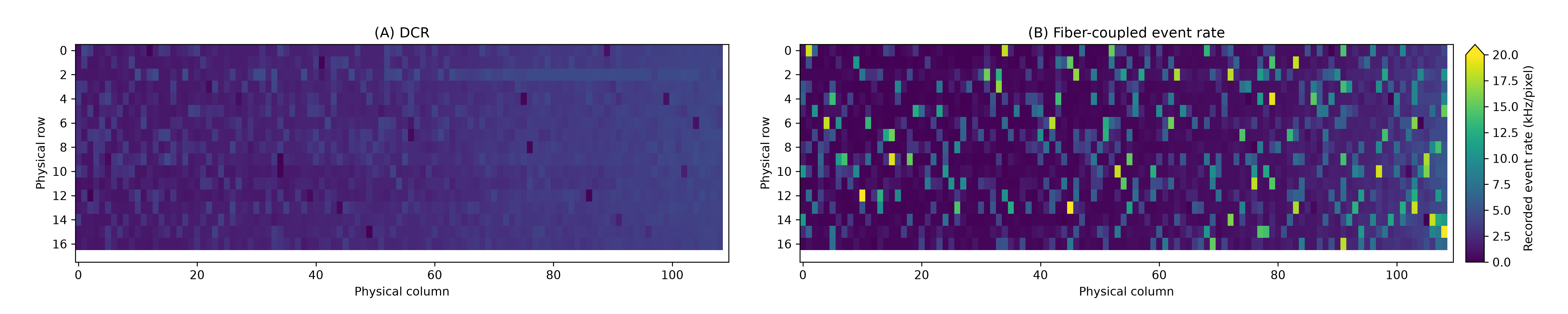}{0.9}
 \caption{Spatial event-rate maps without and with the WLS fiber, displayed on a common color scale.}
 \label{fig:maps}
\end{figure}

Table~\ref{tab:background} summarizes the DCR statistics and Figure~\ref{fig:maps} presents both rate maps. With the fiber coupled, localized increases in recorded activity were observed. The Gaussian-smoothed positive residual map exhibits a dominant peak near columns 77--78 and row 9, as estimated visually.

\begin{figure}[!htbp]
 \centering
 \begin{minipage}[t]{0.48\linewidth}
  \centering\vspace{0pt}
  \manuscriptfig{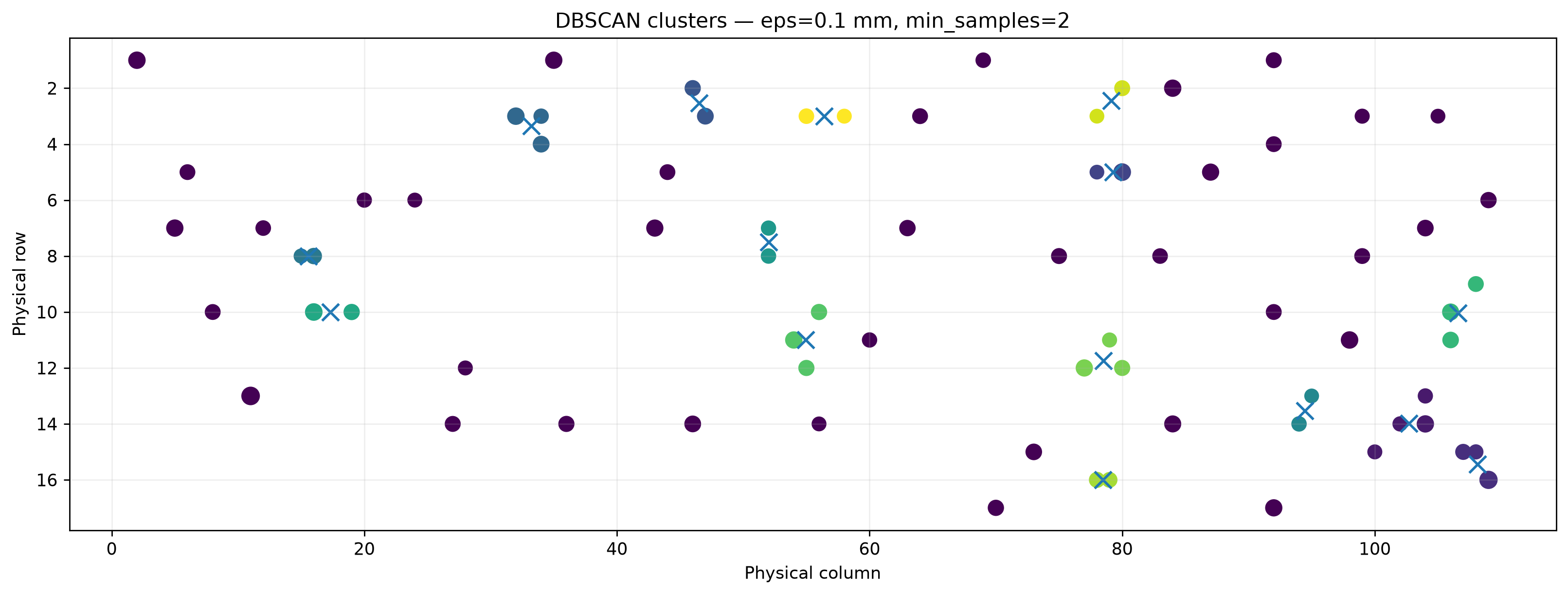}{0.9}
  \par\small (A)
 \end{minipage}
 \begin{minipage}[t]{0.48\linewidth}
  \centering\vspace{0pt}
  \manuscriptfig{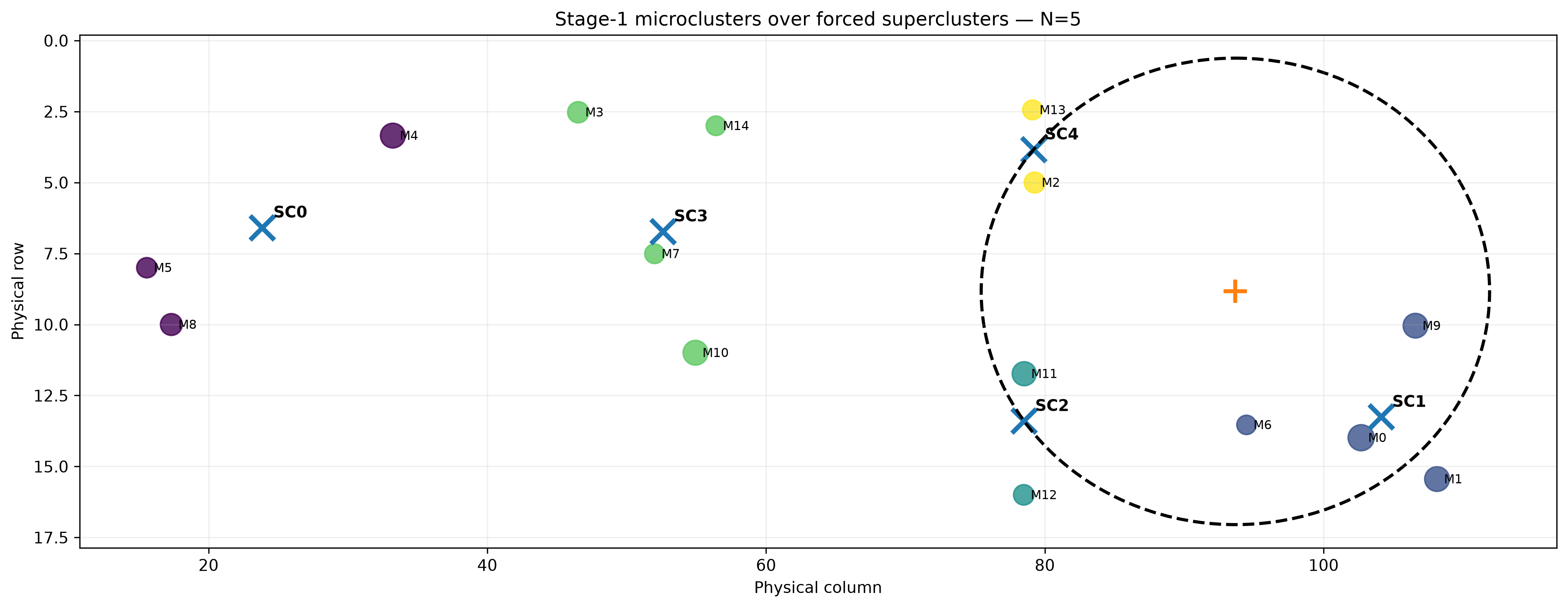}{0.9}
  \par\small (B)
 \end{minipage}
 \caption{Spatial clustering: (A) DBSCAN microclusters and (B) five-supercluster partition. The dashed contour and associated marker denote the selected disk and its center.}
 \label{fig:clusters}
\end{figure}

% Confirm the upstream masked-map construction and address convention before asserting an identical analysis domain for both streams.
Of the 1,975 pixels entering the clustering analysis, statistical selection retained 74 candidates (3.75\%). DBSCAN classified 37 as spatial noise and organized the remaining 37 pixels into 15 microclusters (Figure~\ref{fig:clusters}A).

\subsection{Localization Stability}
\label{sec:stability_results}

The enclosed support increases from 41.84\% to 55.84\% between $N_{\mathrm{SC}}=3$ and 4, remaining constant for the subsequent partitions. 
The microcluster centroids are partitioned using weighted $k$-means, where $N_{\mathrm{SC}}$ denotes the prescribed number of superclusters. However, constant enclosed support does not necessarily imply spatial stability.

Figure~\ref{fig:stability} shows a spatial stability plateau for $N_{\mathrm{SC}}=5$--7. Within this interval, the localization disk center remains unchanged at $(3.081768,\,0.645175)$~mm, with an enclosed support of 55.84\% and an RMS compactness of 0.530~mm.

The three configurations select an identical set of 460 pixels, yielding a pairwise Jaccard index of 1.00. The five-supercluster configuration was therefore selected as the least complex partition within the observed stability plateau, without relying on the optical peak or nominal mechanical coordinates.
\subsection{Optical Coupling Region}
\label{sec:region_results}

\begin{figure}[!htbp]
 \centering
 \manuscriptfig{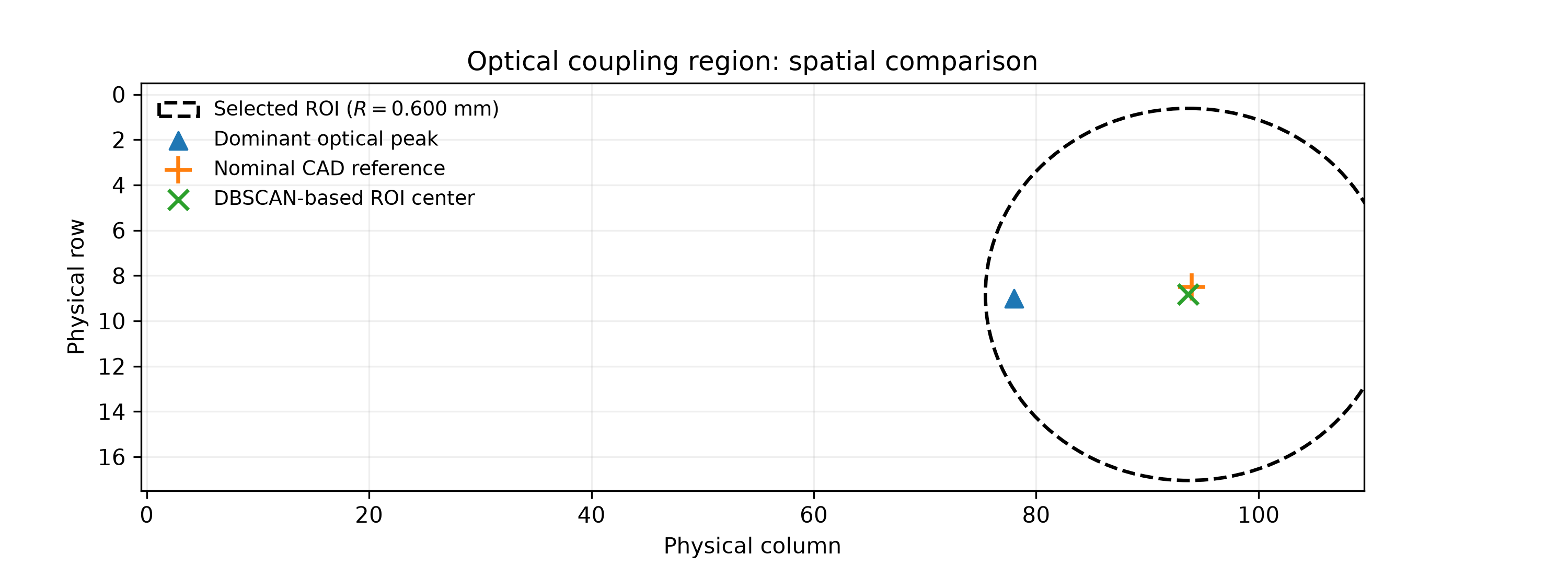}{0.6}
\caption{Spatial comparison of the nominal mechanical
reference, the dominant optical response peak, and the
center of the selected optical coupling region.
The dashed contour represents the localization disk
with a radius of 0.600~mm. Both reference positions
lie within the identified region under the adopted coordinate registration.}
\label{fig:spatial_comparison}
\end{figure}

% Confirm final selected partition and support/compactness from supercluster_sweep_summary.csv.
Table~\ref{tab:localization} summarizes the reported localization and derived ROI metrics. Figure~\ref{fig:spatial_comparison} compares the selected disk center with the dominant optical peak and nominal CAD reference. In the adopted coordinate system, both references lie within the ROI; the nominal mechanical displacement is 4.4\% of the fiber radius. Restricting subsequent sequential acquisitions to the ROI would reduce the number of nominal pixel measurements by 76.77\%.
\section{Discussion}
\label{sec:discussion}

The proposed procedure provides a quantitative alternative to the visual delimitation of the optical coupling region by combining the measured sensor response with the nominal fiber dimensions, without prescribing its location or assuming an analytical optical response profile.

Despite the dominant instrumental background, the accumulated sensor response preserves spatial information potentially associated with the coupling configuration. Optical excitation, temperature-dependent dark activity, and modifications of the thermal boundary conditions introduced by the mechanical coupling structure may all contribute to this spatial distribution. DBSCAN exploits the spatial connectivity of elevated responses rather than discriminating individual photon-induced events from dark events. The combination of local clustering and the characteristic geometrical scale of the fiber allows spatially fragmented responses to be associated within a physically constrained region.

The identical pixel sets obtained for five to seven superclusters demonstrate localization stability within this partition interval. The containment of both the dominant optical response peak and the nominal mechanical reference establishes spatial agreement under the adopted geometrical assumptions, with a displacement between the localization disk center and the mechanical reference below 5\% of the fiber radius. Differences between the optical and mechanical references may arise from manufacturing, machining, and assembly tolerances, as well as variations in the thickness and uniformity of the optical cement layer.

The individual contributions of optical excitation and temperature-dependent dark activity have not been independently quantified. Moreover, the nominal mechanical agreement does not establish absolute localization accuracy, and background subtraction does not correct pile-up or dead-time effects \cite{Incoronato2021SPAD}.

The identified ROI comprises 23.23\% of the sensor array, providing a quantitative basis for restricting subsequent acquisitions. Although the enclosed clustering support does not directly quantify the fraction of optical activity retained, this spatial selection constitutes a first step toward reducing communication bandwidth requirements and improving readout efficiency, whose experimental evaluation is reserved for future studies. The procedure may be adapted to other fiber-to-SPAD coupling configurations by incorporating their corresponding sensor geometry and nominal fiber dimensions.

% Bibliography: keep the existing project bibliography and citation keys.
\bibliographystyle{Frontiers-Vancouver}
\bibliography{biblio}

\section*{Figure captions}

\begin{figure}[!htbp]

 \centering
 \begin{minipage}[t]{0.48\linewidth}
  \centering\vspace{0pt}
  \manuscriptfig{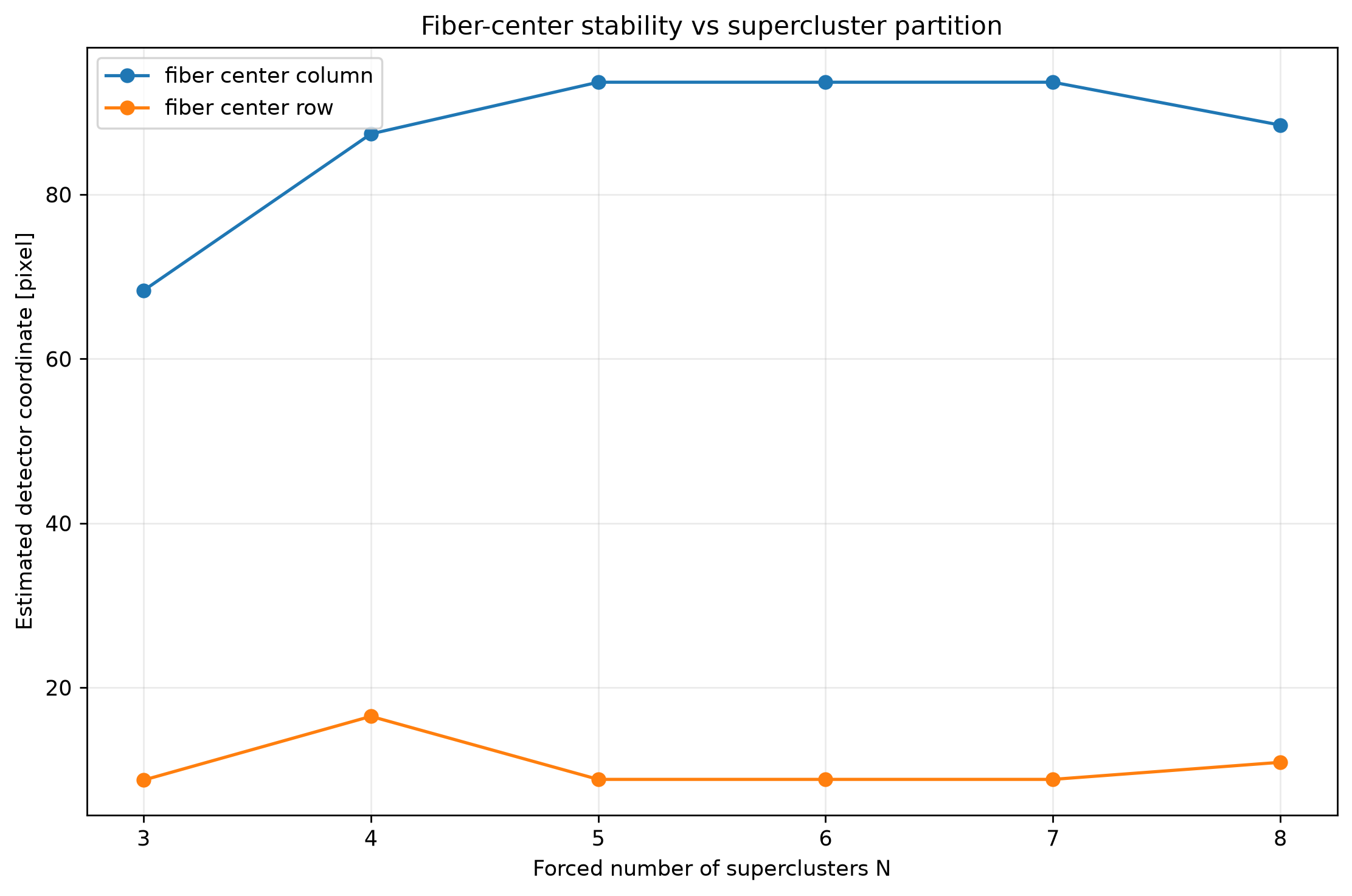}{0.8}
  \par\small (A)
 \end{minipage}\hfill
 \begin{minipage}[t]{0.48\linewidth}
  \centering\vspace{0pt}
  \manuscriptfig{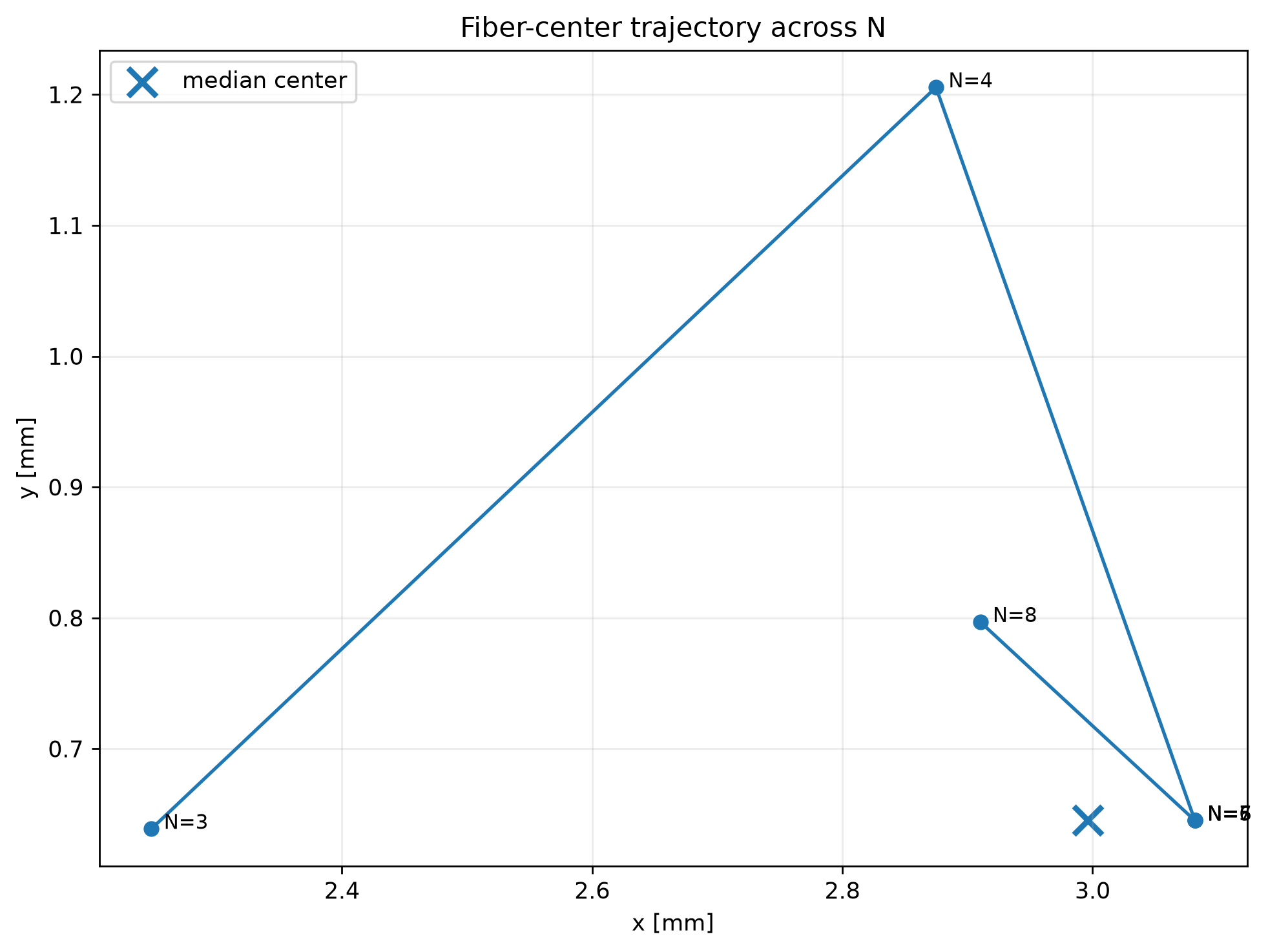}{0.7}
  \par\small (B)
 \end{minipage}
\caption{Spatial stability of the optical coupling
region for a fixed search radius of 0.600~mm.
(A) Localization disk-center coordinates as a
function of the number of superclusters.
(B) Corresponding spatial trajectory in physical
coordinates. A stability plateau is observed for
$N_{\mathrm{SC}}=5$--7.}
\label{fig:stability}
 \label{fig:stability}
\end{figure}

\begin{table}[!htbp]
\centering
\small
\renewcommand{\arraystretch}{0.95}
\setlength{\tabcolsep}{3pt}

% ==================== TABLE 1 ====================
\begin{minipage}[t]{0.49\linewidth}
\centering
\vspace{0pt}
\caption{Clustering and localization parameters.}
\label{tab:sensitivity_parameters}

\begin{tabular}{ll}
\toprule
Parameter & Value \\
\midrule
Candidate normalization & Robust $z$-score \\
Robust $z$-score threshold & 1.50 \\
DBSCAN radius & 0.100~mm \\
Minimum sample count & 2 \\
Supercluster range & 3--8 \\
KMeans initializations & 100 \\
KMeans random state & 42 \\
Localization radius & 0.600~mm \\
\bottomrule
\end{tabular}
\end{minipage}
\hfill
% ==================== TABLE 2 ====================
\begin{minipage}[t]{0.49\linewidth}
\centering
\vspace{0pt}
\caption{DCR statistics across valid pixels.}
\label{tab:background}

\begin{tabular}{lr}
\toprule
Quantity & Value \\
\midrule
Mean (kHz/pixel) & 2.700 \\
Median (kHz/pixel) & 2.750 \\
Spatial SD (kHz/pixel) & 0.950 \\
Quartiles Q1--Q3 & 1.880--3.490 \\
Range (kHz/pixel) & 0.017--4.730 \\
Valid pixels & 1,853/1,980 \\
\bottomrule
\end{tabular}
\end{minipage}

\end{table}

\begin{table}[!htbp]
 \centering
 \caption{Reported localization and ROI metrics on the nominal array. Mechanical agreement assumes nominal assembly and active-matrix registration.}
 \label{tab:localization}
 \begin{tabular}{lr}
 \toprule
 Quantity & Value \\
 \midrule
 Disk center $(x,y)$ (mm) & $(3.082,\,0.645)$ \\
 Disk center $(c,r)$ & $(93.67,\,8.83)$ \\
Mechanical reference $(x,y)$ (mm)
& $(3.092,\,0.621)$ \\

Nominal reference displacement (mm)
& 0.026 \\

Normalized mechanical displacement
& 0.044 \\
 Enclosed supercluster centers & 3 \\
 Enclosed support (\%) & 55.84 \\
 RMS compactness (mm) & 0.530 \\
 Optical peak $(c,r)$ (estimated) & $(77\text{--}78,\,9)$ \\
 Normalized optical peak displacement & 0.86--0.91 \\
 Pixels within ROI & 460 \\
 Selected array fraction (\%) & 23.23 \\
 Potential acquisition reduction (\%) & 76.77 \\
 Selected number of superclusters & 5 \\
Spatial stability interval & 5--7 \\
Enclosed-support plateau & 4--8 \\
Maximum plateau displacement (mm) & 0.000 \\
Minimum plateau ROI overlap (\%) & 100 \\
 \bottomrule
 \end{tabular}
\end{table}

\end{document}